%% file: main.tex
\documentclass[letterpaper]{article}
\usepackage[preprint]{aaai2027}
\usepackage[hyphens]{url}
\usepackage{graphicx}
\usepackage{natbib}
\usepackage{caption}
\usepackage{booktabs}

\usepackage{amsmath}
\usepackage{amssymb}
\usepackage{multirow}
\usepackage{tabularx}
\usepackage[capitalise]{cleveref}
\usepackage{makecell}
\usepackage{microtype}
\newcolumntype{C}{>{\centering\arraybackslash}X}

\title{ReflexiveMarket: Counterfactual Analysis of Adaptive Dynamics in Endogenous LLM-Agent Markets}
\author{
    Tianmi Ma\textsuperscript{\rm 1},
    Xian Zhong\textsuperscript{\rm 1,}\corresponding,
    Jiawei Du\textsuperscript{\rm 2},
    Wenxin Huang\textsuperscript{\rm 3,}\corresponding,
    Xu Wang\textsuperscript{\rm 1},
    Lin Li\textsuperscript{\rm 4,1},
    Joey Tianyi Zhou\textsuperscript{\rm 5,2}
}
\affiliations{
    \textsuperscript{\rm 1}Hubei Key Laboratory of Transportation Internet of Things, School of Artificial Intelligence, Wuhan University of Technology\\
    \textsuperscript{\rm 2}Institute of Advanced Intelligence and Computing, Agency for Science, Technology and Research (A*STAR), Singapore\\
    \textsuperscript{\rm 3}Hubei Key Laboratory of Big Data Intelligent Analysis and Application, School of Computer Science, Hubei University\\
    \textsuperscript{\rm 4}School of Digital Sciences (Institute of Digital Publishing), Wuhan University of Technology\\
    \textsuperscript{\rm 5}School of Computing and Information Systems, Singapore Management University, Singapore\\
    \{matianmi, zhongx, wangx, cathylilin\}@whut.edu.cn, \{dujw, zhouty\}@a-star.edu.sg, wenxinhuang\_wh@163.com
}

\newcolumntype{L}{>{\raggedright\arraybackslash}X}

\begin{document}

\maketitle

\begin{abstract}
Large language models (LLMs) enable autonomous financial agents whose adaptive decisions can reshape the markets they trade in. Recent LLM-agent trading environments go beyond static backtesting by letting agent actions affect subsequent market states, yet they mainly evaluate reasoning and trading performance, leaving unclear how collective behavior reshapes the mechanisms governing signal-linked opportunities. Attribution is difficult because competition, trading capacity, information alignment, price feedback, and strategy adaptation co-evolve. We propose a controllable and auditable reflexive market testbed (\textsc{ReflexiveMarket}) for counterfactual analysis of adaptive dynamics in endogenous LLM-agent markets. It unifies public information, agent decisions, order execution, price formation, and strategy updates in one pipeline, enabling matched interventions on individual mechanisms. In the order-book comparison, proportional capacity scaling eliminates unfilled buy notional and reverses the decline in market returns observed as population increases under fixed capacity. Residual opportunity attenuation remains visible under scaled depth. In separate batch net-flow experiments, aligned information increases target-directed order submissions and strengthens feedback-induced valuation-gap compression at both tested population sizes. Factorial interventions separate the effects of information alignment and closing-price feedback. A frozen signal-aware rule preserves the direction of these effects when substituted for eight LLM policies. \textsc{ReflexiveMarket} shifts LLM-agent market evaluation from performance comparison to counterfactual analysis of adaptive market dynamics.
\end{abstract}

\begin{links}
    \link{Code}{https://github.com/MTMQuantAI/Agent-Trading-Arena}
\end{links}

\section{Introduction}

Large language models (LLMs) have demonstrated rapidly advancing capabilities in reasoning, memory, iterative self-improvement, and multi-agent interaction. In finance, recent studies have developed domain-specific models, instruction-tuning pipelines, and evaluation benchmarks for financial language tasks~\citep{hu2024sportsmetrics,wu2023bloomberggpt,yang2023investlm}. Meanwhile, LLM-based financial agents with memory, role specialization, multi-agent deliberation, and tool use have been explored~\citep{yang2024finrobot,yuan2026alphacrafter,shinn2023reflexion}. This progression toward interactive agent ecosystems enables digital-twin financial markets and raises a market-level question: how does collective participation reshape market opportunities?

\begin{figure}[!t]
	\centering
	\includegraphics[width = \linewidth]{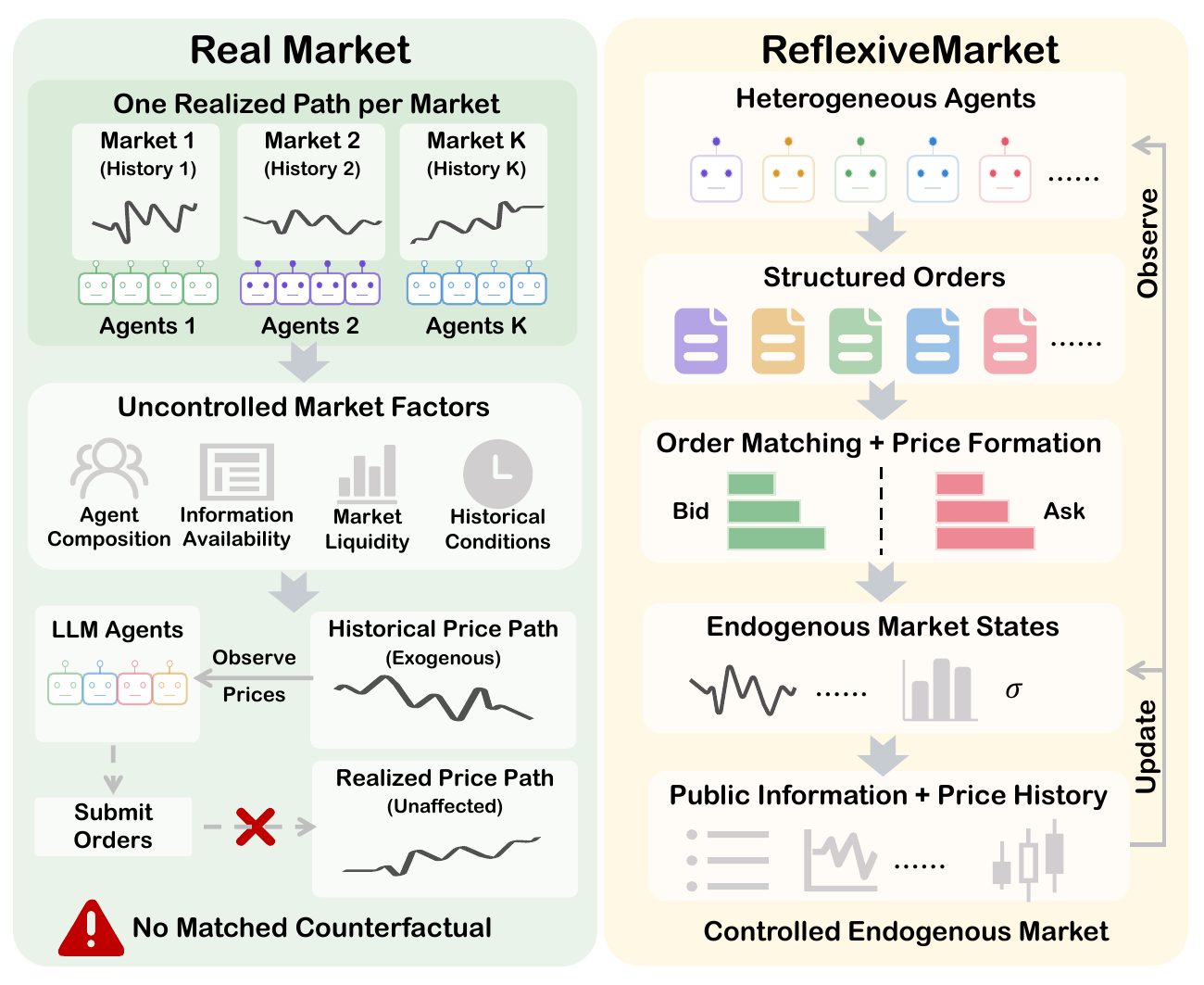}
	\caption{From static evaluation to controlled market experiments. Fixed-path evaluations hold prices external to agent decisions. \textsc{ReflexiveMarket} lets agent orders shape subsequent prices and observations, enabling matched counterfactual interventions on participation, capacity, information, feedback, and policy updating.}
	\label{fig:motivation}
\end{figure}

However, most evaluations cannot answer this question because they backtest agents on fixed historical or exogenous price paths. Such settings evaluate decisions conditional on a given market trajectory, but cannot capture how markets evolve when agents interact with and reshape their environments. Recent LLM-agent trading environments introduce endogenous price formation by allowing competitive agents to influence market dynamics~\citep{ma2025arena}. These environments primarily evaluate agent capabilities and trading performance, leaving the mechanisms through which collective interactions create or eliminate market opportunities largely unexplored.

The Adaptive Markets Hypothesis (AMH) views opportunities as transient and responsive to competition, learning, and changing market conditions~\citep{lo2004adaptive,lo2017adaptive}. Multiple mechanisms can produce superficially similar outcomes. When more agents trade on a signal, realized returns may decline because orders go unfilled or because executed trades move prices and leave a smaller edge. Real markets offer limited control over these coupled processes, while traditional agent-based models typically represent adaptation through stylized policies~\citep{arthur2018asset,lebaron2006agent,farmer2009economy}. We combine controls over execution and price feedback with heterogeneous LLM and rule-based policies, as illustrated in \cref{fig:motivation}. A market can execute a larger share of submitted orders while leaving less of the original signal edge. Tracking execution alongside a target-relative opportunity metric lets us identify this pattern even when market returns recover.

To this end, we introduce a controllable and auditable reflexive market testbed (\textsc{ReflexiveMarket}) for counterfactual analysis of adaptive dynamics in endogenous LLM-agent markets. \textsc{ReflexiveMarket} constructs an endogenous closed loop connecting public information, heterogeneous agent decisions, order submission, market execution, price formation, and subsequent policy updates. Agent decisions influence market states, while updated states provide feedback for future decisions. Beyond establishing this loop, \textsc{ReflexiveMarket} exposes agent participation, trading capacity, information alignment, endogenous price feedback, and policy adaptation as intervention variables, enabling analysis of their effects on opportunity dynamics.

We study three questions. First, how much of the return decline at fixed capacity comes from limited matching depth? We compare population scaling under fixed and proportional capacity, then vary matching depth and impact liquidity separately. Second, after capacity is normalized, how does information alignment change order submissions and feedback-induced opportunity compression? We cross public information alignment with closing-price feedback and test robustness in a separate private-signal experiment. Third, how sensitive are the aggregate responses to the policy used, and do agents' own outcomes change subsequent decisions? We test a frozen signal-aware rule and use a separate checkpoint experiment to measure the incremental effects of own-outcome updates.

The main contributions are summarized as threefold:
\begin{itemize}
    \item We develop \textsc{ReflexiveMarket}, an auditable reflexive market testbed with intervention controls for participation, matching depth, impact liquidity, public or private information, closing-price feedback, and policy updating.
    \item We design paired protocols that replay shared pre-intervention LLM calls and compare matched continuations. Separate order-book and batch net-flow interventions identify execution congestion and information-conditioned feedback compression, respectively.
    \item Scaling matching depth alone raises mean agent return by $8.66$~percentage points. In batch net flow, aligned information increases feedback-induced gap compression in all eight seed blocks at each tested scale. Signal-aware rule substitution preserves the direction of the aggregate effects, while own-outcome updates produce near-zero mean incremental benchmark-adjusted return contrasts.
\end{itemize}

\section{Related Work}

\subsection{LLM-Based Financial Agents}

Recent advances in large language models (LLMs) have enabled financial models and agents with capabilities in financial understanding, numerical reasoning, planning, and tool-assisted decision making. Existing studies have developed domain-specific pretraining models, instruction-tuning pipelines, and benchmarks for financial tasks~\citep{yang2023fingpt,chen2021finqa,chen2022convfinqa,xie2023pixiu}. Beyond standalone models, LLM-based financial agents incorporate memory, role specialization, deliberation, portfolio construction, and tool use~\citep{xia2026hivemind,li2023tradinggpt,yu2024fincon,li2026trusttrade}, leveraging general agent frameworks for reasoning-action loops and multi-agent interaction~\citep{zhao2024expel,yao2022react,wu2023autogen,park2023generative}. However, most evaluations remain agent-level backtests on fixed historical or exogenous price paths, which measure individual performance but cannot characterize how market opportunities evolve through endogenous interactions among adaptive agents.

\subsection{Endogenous Agent Markets and Market Simulation}

Agent-based finance and microstructure research shows that heterogeneous agents, order flow, and liquidity jointly shape market behavior~\citep{lux1998socio,lux1999scaling,chiarella2007heterogeneous,hommes2006heterogeneous,farmer2009economy,kyle1985continuous,hasbrouck1991measuring,cont2014price}. Simulators such as ABIDES-Gym~\citep{amrouni2021abidesgym}, JAX-LOB~\citep{frey2023jaxlob}, and PyMarketSim~\citep{mascioli2024pymarketsim} already provide endogenous prices for controlled studies, as do imitation-learning markets used to train reinforcement-learning (RL) traders~\citep{zhang2026interactive}. These agents follow rules or trained policies, whereas LLM agents must be tested: they show human-like biases such as herding and deference to authority~\citep{liu2025cogmir}, which can be measured and programmed~\citep{liu2026cobra}. LLMs have been studied as configurable economic agents~\citep{horton2023large,aher2023simulate,li2024econagent}, within multi-agent RL~\citep{ma2026think}, and in market simulations of collective trading, price formation, emergent behavior, market structure, and self-improvement~\citep{zhang2024stockagent,lopezlira2025trade,piao2026marketsim,saxena2026machinespirits,ma2026evolving}; Agent Trading Arena lets competing LLM agents move prices directly~\citep{ma2025arena}, and TwinMarket models social feedback with varying activation~\citep{yang2025twinmarket}. These studies primarily characterize agent or market behavior under endogenous dynamics. \textsc{ReflexiveMarket} uses shared pre-intervention trajectories and paired mechanism settings to estimate contrasts while recording the information, orders, and executions that produce them.

\subsection{Adaptive Markets and Counterfactual Analysis}

Classical market-efficiency theory studies how information is incorporated into prices~\citep{fama1970efficient,fama1991efficient,malkiel2003efficient}, while related studies investigate information aggregation, liquidity, costly information acquisition, and deviations from random-walk assumptions~\citep{lo1988stock,hayek2013use,morris2002social,diamond1991disclosure,goldstein2017information,grossman1980impossibility}. The Adaptive Markets Hypothesis (AMH) extends this perspective by characterizing efficiency as a dynamic outcome of learning, competition, and ecological adaptation~\citep{lo2004adaptive,lo2017adaptive}. However, evaluating such adaptive mechanisms in real markets remains challenging because competition, information, liquidity, price feedback, and strategy adaptation are tightly coupled. \textsc{ReflexiveMarket} addresses this challenge through matched counterfactual interventions that disentangle how participation, capacity, information alignment, feedback, and adaptation shape opportunity dynamics.

\section{\textsc{ReflexiveMarket} Design}

\subsection{Market Overview}

\textsc{ReflexiveMarket} records the endogenous feedback loop from information to agent orders, executions, prices, and subsequent decisions. Agents receive a common lagged factual board. Designated experiments add an aligned or neutral public valuation card, or assign informative or placebo valuations privately. Submitted orders influence executions, prices, account states, and future observations. Prices, information inputs, orders, strategy cards, accounts, and model-call traces are recorded for mechanism analysis.

\begin{figure*}[!t]
	\centering
	\includegraphics[width = 0.98\linewidth]{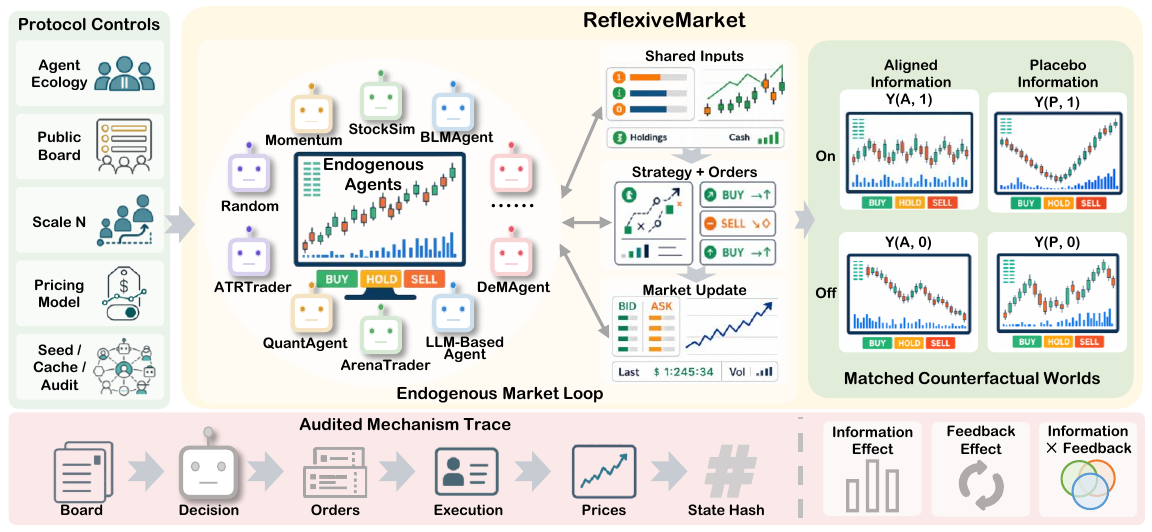}
	\caption{Overview of \textsc{ReflexiveMarket} and counterfactual design. The protocol controls agent ecology, public information, population scale, pricing mechanisms, and audit states. Heterogeneous agents transform information into orders, prices, and updated states, forming an endogenous feedback loop. A matched $2\times2$ counterfactual design isolates information, feedback, and interaction effects through auditable mechanism traces.}
	\label{fig:framework}
\end{figure*}

\cref{fig:framework} summarizes the protocol. Experimental controls specify the agent ecology, public-board condition, population size ($N$), market update rule, and audit settings. At each round, heterogeneous LLM-based and rule-based agents generate standardized buy, sell, or hold actions. LLM-based agents additionally produce auditable rationales and strategy cards when supported by their decision architecture. The market layer aggregates orders, records executions, updates portfolios, wealth, and prices, and returns the resulting state for the next decision round. Complete trajectories are stored in an audited market database, enabling controlled comparisons across market conditions. The central feature is reflexivity: each agent acts on a market state partially shaped by previous agent decisions.

The protocol aims to make AMH-compatible mechanisms measurable rather than reproduce a real exchange. It operationalizes this goal through controlled interventions on population size, matching depth, impact liquidity, information access, closing-price feedback, and state-dependent policy updating. By varying these dimensions counterfactually, we test whether observed opportunity attenuation arises from execution congestion, information-directed order flow, endogenous price adjustment, or state-dependent policy adaptation. Here, ``adaptive'' refers to operational adaptation rather than evolutionary learning: agents are not retrained during a run but condition decisions on updated prices, portfolios, memory states, public-board traces, and class-specific policies. Strategy cards and order logs make these state-dependent changes observable, enabling separation of endogenous market formation from fixed-path agent evaluation.

\subsection{Agent Decisions, Clearing, and Price Formation}
\label{sec:method}

We model the generated market as a discrete-time price feedback system. Let $S_t$ be the market state entering Day~$t$, $\mathcal H_t$ the recorded history, and $\mathcal B_t$ the ranked public board. Then
\begin{equation}
\begin{aligned}
    S_t &= \left(P_t,O_t,R_t\right),\\
    \mathcal H_t &= \left\{
        S_0,A_{1:N,0},\omega_{1:N,0},E_0,\ldots,S_t,A_{1:N,t}
        \right\},\\
    \mathcal B_t &= \beta\left(\mathcal H_t\right),
\end{aligned}
\label{eq:market_state}
\end{equation}
where $P_t\in\mathbb R^{K}$ is the price vector for $K$ stocks, $O_t$ records aggregate order pressure, imbalance, and liquidity, and $R_t$ contains latent background regime variables. The board summarizes lagged market states, return statistics, prior order activity, available strategy cards, and factual rankings.

For agent $i$, the state $A_{i,t}$ contains memory $m_{i,t}$, holdings $h_{i,t}$, cash $c_{i,t}$, class $\tau_i$, and strategy state $z_{i,t}$ where applicable. The available information $\mathcal I_{i,t}$ includes the common board and any assigned valuation card. The class-specific observation and action maps give
\begin{equation}
\begin{aligned}
    A_{i,t} &= \left(m_{i,t},h_{i,t},c_{i,t},\tau_i,z_{i,t}\right),\\
    x_{i,t} &= g_{\tau_i}\left(\mathcal I_{i,t},A_{i,t}\right),\\
    a_{i,t} &= f_{\tau_i}\left(x_{i,t};\theta_i\right),\\ 
    \omega_{i,t} &= \Gamma\left(a_{i,t}\right)\in\Omega,
\end{aligned}
\label{eq:agent_decision}
\end{equation}
where $\Gamma$ converts language-based or rule-based decisions into a standardized order $\omega_{i,t}$ from the common buy-sell-hold order space $\Omega$. The action is parsed into structured buy, sell, or hold orders, together with an auditable rationale or strategy card when applicable. The endogenous market transition is
\begin{equation}
	\left(E_t, S_{t+1},A_{1:N,t+1}\right)=\mathcal{M}_{\mathrm{endo}}\left(S_t,A_{1:N,t},\omega_{1:N,t}\right),
	\label{eq:transition}
\end{equation}
where $E_t$ records executions and unfilled quantities. The transition updates executions, prices, account states, residual orders, memories, and strategy states. The key property is not that every individual trade has a large price impact, but that collective agent responses modify the future environment faced by all participants.

\paragraph{Clearing Protocols.} 

\textsc{ReflexiveMarket} supports two controlled clearing protocols. Under the client-to-client order-book protocol, active buy and sell orders are matched stock by stock subject to cash, inventory, and daily price-limit constraints. Matched quantities are settled between accounts, while unmatched or partially matched quantities are recorded as residual order pressure. Under the batch net-flow protocol, client orders are cleared against a stylized external liquidity provider. Cleared buy and sell notionals are aggregated before the daily closing price is formed, allowing the order-flow-to-closing-price channel to be independently enabled or disabled while holding the execution rule fixed. Under both protocols, submitted, executed, and unfilled quantities are recorded for execution-quality and capacity diagnostics.

\paragraph{Price Formation.} 

The order-book protocol adopts a transaction-level price-update rule combining transaction prices, normalized trading pressure, recent price trends, and stochastic perturbations. The batch net-flow protocol uses normalized cleared flow and a clipped impact function to form the close:
\begin{equation}
\begin{aligned}
    q_{k,t}^{\mathrm{clr}} &=
       \frac{b_{k,t}-s_{k,t}}{L_{k,t}},\\
    \phi\left(q\right) &= \operatorname{clip}\left(
       \lambda\operatorname{sgn}\left(q\right)\left|q\right|^\gamma,
       -\bar\phi,\bar\phi\right),\\
    P_{k,t+1} &= P_{k,t}\exp\left(
       r^{\mathrm{base}}_{k,t}+\eta_{\mathrm{FB}}
       \phi\left(q_{k,t}^{\mathrm{clr}}\right)\right),
\end{aligned}
\label{eq:batch_closing_price}
\end{equation}
where $b_{k,t}$ and $s_{k,t}$ denote cleared buy and sell notionals evaluated at the reference price, and $L_{k,t}$ represents impact liquidity. The parameter $\lambda$ controls impact strength, $\gamma$ determines the curvature of the nonlinear impact function, and $\bar{\phi}$ bounds the maximum absolute log-price impact. The term $r^{\mathrm{base}}_{k,t}$ denotes the exogenous baseline log return generated by the background market process, independent of agent order flow. The feedback coefficient $\eta_{\mathrm{FB}}\in\left\{0,1\right\}$ is a binary switch controlling whether aggregate order flow affects future closing prices:
$\eta_{\mathrm{FB}}=1$ enables endogenous price feedback, while $\eta_{\mathrm{FB}}=0$ removes the order-flow-induced component from the closing-price dynamics. Importantly, this ablation only modifies the closing-price formation mechanism. The execution rule, transaction pricing, bid-ask spread, and order matching procedure remain unchanged, ensuring that the comparison isolates the causal effect of market feedback.

\subsection{Information and Audit Trail}

Under the ranked-board condition, $\beta\left(\cdot\right)$ summarizes lagged market states, return statistics, prior order activity, strategy cards, and factual rankings, without introducing private signals, predictions, or trading recommendations. All agents receive the same $\mathcal{B}_t$, while the class-specific observation and policy maps $g_{\tau_i}$ and $f_{\tau_i}$ determine how agent $i$ processes and responds to it.
The market layer jointly processes all standardized orders as specified in \cref{eq:transition}. The corresponding audit record is
\begin{equation}
    \mathcal T_t=\left(
      \mathcal B_t,\left\{x_{i,t},a_{i,t},\omega_{i,t}\right\}_{i=1}^{N},
      E_t,S_{t+1}\right),
\label{eq:audit_record}
\end{equation}
making the full information-decision-order-execution chain observable.
When closing-price feedback is enabled, trades with nonzero price impact can alter future prices. The updated state enters $\mathcal{H}_{t+1}$ and informs $\mathcal{B}_{t+1}$, closing the loop from public information through orders and executions to subsequent observations.

\section{Experimental Evaluation}

We use two complementary protocols. The order-book experiments examine population scaling and execution capacity. The batch net-flow experiments examine how information alignment affects closing-price feedback and test the interaction under policy substitution and private signals. A separate checkpoint experiment evaluates the effects of own-outcome policy updates.

\subsection{Matched Experimental Setup}

We conduct paired simulator interventions and define the seed-level contrast for outcome $Y$ as $\Delta_s\left(Y\right)=Y_s^{(T)}-Y_s^{(C)}$, where $T$ and $C$ are the treatment and control conditions. Each pair starts from a shared state and uses a common seed schedule. Where the intervention branches from a shared trajectory, pre-intervention LLM calls are replayed to match the histories; subsequent decisions can respond to the resulting states. Scale and capacity experiments use the order-book protocol with $N\in\left\{20,50,100\right\}$ over a fixed stock universe. Under fixed depth (\textsc{FD}), each stock's reference matching quantity remains unchanged as $N$ increases; under scaled depth (\textsc{SD}), it is multiplied by $N/20$ to preserve per-capita matching capacity. The joint capacity control also scales impact liquidity by $N/20$, and the component-wise ablation varies each lever separately. The information-feedback experiment uses the batch net-flow protocol with proportional impact liquidity. The baseline ecology comprises ten prespecified classes spanning baseline, memory-based, and debate-style LLM agents, technical and quantitative agents, portfolio optimizers, fundamental news agents, and rule-based or passive participants. All LLM classes share DeepSeek-V4-Pro; heterogeneity arises from class-specific prompts, memory, information processing, and order pipelines. For information-feedback analysis, classes are prospectively grouped into direct-text, postprocessed-text, and background cohorts.

\subsection{Order Book: Population Scaling and Execution Congestion}

\paragraph{Execution and Opportunity Metrics.}

We characterize generated market environments along three complementary dimensions: market-level opportunity, execution constraints, and adaptive differentiation. Specifically, we report six primary outcomes: early market drift, unfilled buy notional, cumulative equal-weight market return, mean agent return, signal edge, and between-class return dispersion, together with additional execution and residual-opportunity diagnostics. Early market drift captures initial market adjustment and is measured as the average daily equal-weight market return over the first five trading days. To quantify execution constraints, let $b_{k,t}^{\mathrm{sub}}$ and $b_{k,t}^{\mathrm{exe}}$ denote the submitted and executed buy notionals for stock $k$ at trading time $t$, respectively. We measure execution congestion through the unfilled buy notional rate:
\begin{equation}
    U^{\mathrm{buy}}
    = \frac{\sum_{t,k}\left(b_{k,t}^{\mathrm{sub}}-b_{k,t}^{\mathrm{exe}}\right)}
           {\sum_{t,k}b_{k,t}^{\mathrm{sub}}}.
\label{eq:unfilled_buy}
\end{equation}
Market return is the mean stock-level buy-and-hold return, while mean agent return is the average cumulative portfolio return across agents. In the order-book experiments, the ranked-board signal edge is the top-ranked stock's next-day market-adjusted return. The batch experiments use a valuation gap to measure the remaining opportunity. Between-class return dispersion is computed as the standard deviation of class-level mean cumulative returns across prespecified agent classes.
For the scaled-depth residual diagnostics, we additionally report target-buy lift, post-window $\left|\mathrm{edge}\right|$, and edge decay. Target-buy lift measures the change in target-stock buy share relative to the matched control, post-window $\left|\mathrm{edge}\right|$ measures the remaining absolute target-relative return component, and edge decay measures its reduction from the response window to the post-event window.

\paragraph{Scale Effects under Fixed Trading Capacity.}

\begin{figure}[!t]
	\centering
	\includegraphics[width = \linewidth]{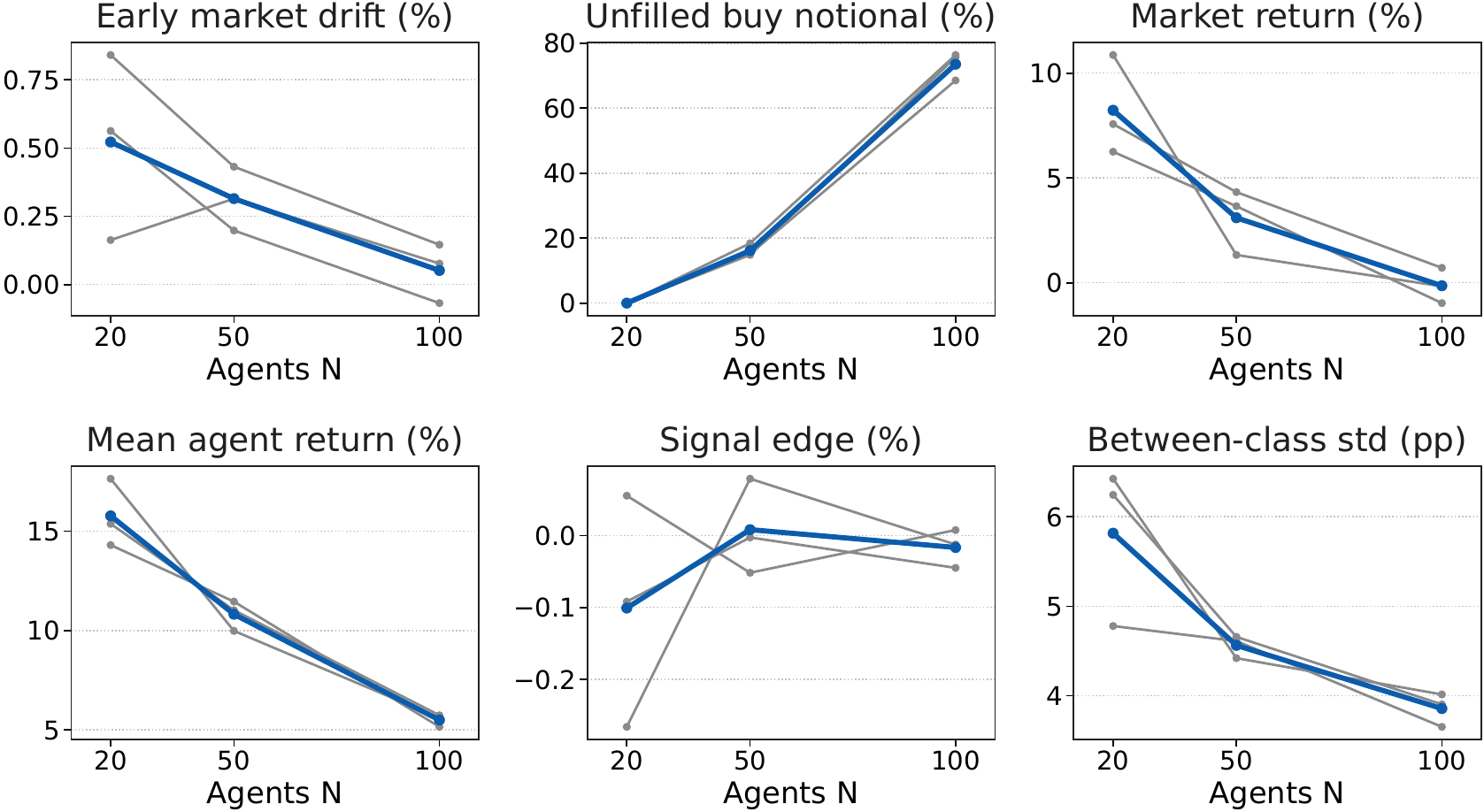}
	\caption{Twenty-day population sweep under fixed trading capacity. Thin gray lines represent matched seeds, and bold lines denote cross-seed means. As the population grows, early market drift, market return, and mean agent return fall, while the unfilled buy notional rate rises sharply.}
	\label{fig:d20_scale}
\end{figure}

\cref{fig:d20_scale} shows how market outcomes vary with population size under fixed trading capacity. Larger populations exhibit lower early market drift, market return, mean agent return, and between-class return dispersion, along with a higher unfilled buy notional rate. From $N=20$ to $N=100$, early market drift decreases from $0.522\%$ to $0.052\%$, market return from $8.23\%$ to $-0.14\%$, and mean agent return from $15.77\%$ to $5.49\%$, while the unfilled buy notional rate increases from $0.0\%$ to $73.5\%$. Matched-seed trajectories show consistent directional trends across runs. The decline in returns accompanies a sharp increase in unfilled buy notional under fixed capacity. We therefore scale capacity with population to test whether attenuation persists after this bottleneck is relaxed.

\paragraph{Capacity Scaling and Execution Congestion.}

\begin{table}[!t]
	\centering
	\small
	\begin{tabularx}{\linewidth}{@{}l|l|ccC@{}}
	\toprule[1pt]
	Capacity & Metric & $N = 20$ & $N = 100$ & $\Delta$ (pp) \\
	\midrule
	\multirow{3}{*}{Fixed}
	& Early drift (\%) & 0.702 & 0.039 & -0.663 \\
	& Market return (\%) & 9.22 & 0.27 & -8.95 \\
	& Buy unfilled (\%) & 0.0 & 76.0 & +76.0 \\
	\midrule
	\multirow{3}{*}{Scaled}
	& Early drift (\%) & 0.426 & 0.628 & +0.202 \\
	& Market return (\%) & 7.54 & 11.80 & +4.26 \\
	& Buy unfilled (\%) & 0.0 & 0.0 & 0.0 \\
	\bottomrule[1pt]
	\end{tabularx}
	\caption{Population scaling under fixed and proportional capacity. Values are means over matched runs in two independent sets. The experimental settings coincide at $N=20$ and differ only in capacity at $N=100$. Each $\Delta$ is the $N=100$ value minus the $N=20$ value, in percentage points (pp). Joint scaling removes unfilled buy notional and reverses the population contrast in market return.}
	\label{tab:crowding_diagnostics}
\end{table}

\cref{tab:crowding_diagnostics} reports the joint capacity control, which uses a separate set of runs from the 20-day sweep. From $N=20$ to $N=100$, fixed capacity produces a $76.0$~pp increase in the unfilled buy notional rate and an $8.95$~pp decline in market return. Scaling both matching depth and impact liquidity by $N/20$ reduces the unfilled rate to zero at both scales and changes the market-return contrast to $+4.26$~pp. In the component-wise ablation, scaling matching depth alone eliminates unfilled buy notional and raises mean agent return by $8.66$~pp (95\% CI $\left[2.2,15.1\right]$~pp). Scaling impact liquidity alone yields no detectable change in mean agent return. This comparison identifies matching depth as the main driver of the recovery in mean agent return in the tested order book.

\paragraph{Residual Opportunity Attenuation after Capacity Normalization.}

\begin{table}[!t]
	\centering
	\small
	\begin{tabularx}{\linewidth}{@{}l|ccC@{}}
	\toprule[1pt]
	Metric & $N=20$ & $N=100$ & $\Delta$ (pp) \\
	\midrule
	Target-buy lift (pp) & +0.308 & +24.953 & +24.645 \\
	Post-window $\left|\mathrm{edge}\right|$ (\%) & 0.680 & 0.441 & -0.239 \\
	Edge decay (pp) & +0.841 & +1.288 & +0.447 \\
	\bottomrule[1pt]
	\end{tabularx}
	\caption{Residual opportunity diagnostics after capacity normalization. Under \textsc{SD-RB}, trading depth scales with population size using replay-balanced adjustment. The $N=100$ condition has a larger target-buy lift, a smaller post-window $\left|\mathrm{edge}\right|$, and greater edge decay.}
	\label{tab:diagnostics}
\end{table}

\cref{tab:diagnostics} reports residual opportunity dynamics under the replay-balanced scaled-depth setting (\textsc{SD-RB}). As the population increases from $N=20$ to $N=100$, the target-buy lift increases from $0.308$ to $24.953$~pp, while post-window $\left|\mathrm{edge}\right|$ decreases from $0.680\%$ to $0.441\%$, and the edge decay increases from $0.841$ to $1.288$~pp. The combination of stronger target buying, a smaller remaining edge, and greater edge decay is consistent with residual opportunity attenuation after capacity normalization. These patterns motivate two further questions: whether information alignment induces feedback-mediated opportunity compression and whether this mechanism generalizes across agent policies.

\subsection{Batch Net Flow: Information and Price Feedback}

\paragraph{Order-Flow and Valuation-Gap Metrics.}

For agent cohort $c$, let $B_{k,c,t}^{\mathrm{sub}}$ and $S_{k,c,t}^{\mathrm{sub}}$ denote submitted buy and sell notionals, and let $L_{k,t}$ denote impact liquidity. Let $k^\star$ be the target stock and $d\in\left\{-1,+1\right\}$ the sign of the injected opportunity. The normalized submitted flow, its target-relative sum, and the information effect are
\begin{equation}
\begin{aligned}
    q_{k,c,t}^{\mathrm{sub}} &=
       \frac{B_{k,c,t}^{\mathrm{sub}}-S_{k,c,t}^{\mathrm{sub}}}{L_{k,t}},\\
    q_{c,t}^{\mathrm{rel}} &= d\left(
       q_{k^\star,c,t}^{\mathrm{sub}}-\frac{1}{K-1}
       \sum_{k\ne k^\star}q_{k,c,t}^{\mathrm{sub}}\right),\\
    Q_c^{\mathrm{rel}} &= \sum_{t=4}^{8}q_{c,t}^{\mathrm{rel}},\\
    I_c &= Q_c^{\mathrm{rel}}\left(\mathrm{aligned},\mathrm{off}\right)
        - Q_c^{\mathrm{rel}}\left(\mathrm{neutral},\mathrm{off}\right),
\end{aligned}
\label{eq:submitted_flow}
\end{equation}
where we report $I_{\mathrm{direct}}$ for direct-text agents and $I_{\mathrm{all}}$ for the full market. Positive values indicate stronger opportunity-directed order flow under aligned information.
Let $P^{\mathrm{cl}}_{k,t}=P_{k,t+1}$ denote the Day~$t$ close and $F_{k,t}$ the reference value. The stock-level and signed target-relative gaps are
\begin{equation}
\begin{aligned}
    g_{k,t}&=\log\left(F_{k,t}/P^{\mathrm{cl}}_{k,t}\right),\\
    G_t&=g_{k^\star,t}-\frac{1}{K-1}\sum_{k\ne k^\star}g_{k,t}.
\end{aligned}
\label{eq:valuation_gap}
\end{equation}
At the Day~3 close, the target reference value is initialized at $P^{\mathrm{cl}}_{k^\star,3}\exp\left(0.04d\right)$, and nontarget values equal their closing prices. Reference values then evolve according to the exogenous simple returns, subject to a floor of $0.01$. At the end of Day~8, for $i\in\left\{\mathrm{aligned},\mathrm{neutral}\right\}$, define
\begin{equation}
\begin{aligned}
A_i&=100\left(\left|G_8\left(i,\mathrm{off}\right)\right|-\left|G_8\left(i,\mathrm{on}\right)\right|\right),\\
\Psi&=A_{\mathrm{aligned}}-A_{\mathrm{neutral}}.
\end{aligned}
\label{eq:feedback_compression}
\end{equation}
Positive $\Psi$ indicates additional feedback-induced gap compression under aligned information. $A_i$ and $\Psi$ are reported in log-gap percentage points (log-gap pp).

\paragraph{Information-Conditioned Feedback Compression.}

\begin{figure}[!t]
	\centering
	\setlength{\tabcolsep}{0pt}
	\begin{tabular}{cc}
	\includegraphics[width = 0.49\linewidth]{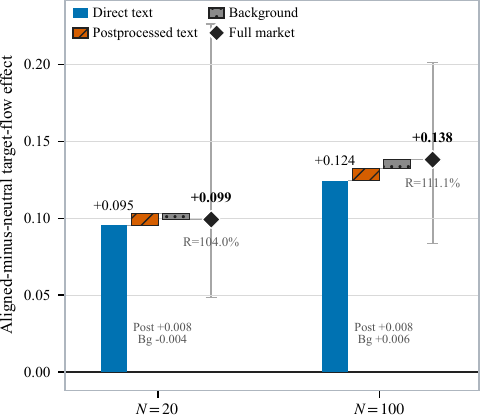} &
	\includegraphics[width = 0.49\linewidth]{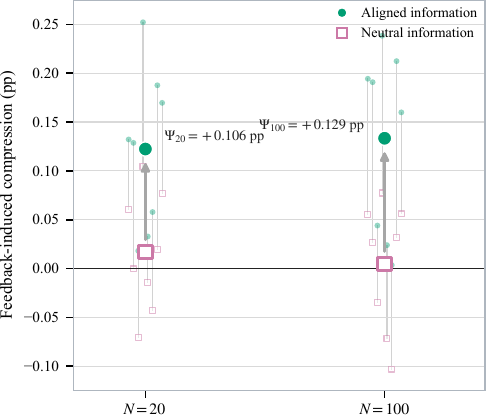} \\
	{\small (a) Agent-Layer Response} & {\small (b) Feedback Compression} \\
	\end{tabular}
    \caption{Information alignment increases order responses and feedback-induced gap compression. Batch net-flow results use eight matched seeds, shown as small markers, with 95\% confidence intervals as whiskers. (a) Filled and hollow markers distinguish submitted and cleared signal-directed flow. (b) Arrows show the additional valuation-gap compression $\Psi$ under aligned information.}
	\label{fig:information_feedback_chain}
\end{figure}

\begin{table*}[!t]
	\centering
	\small
	\begin{tabularx}{\linewidth}{@{}l|CC|CCC@{}}
	\toprule[1pt]
	\multirow{2}[2]{*}{Scale} & \multicolumn{2}{c|}{Signal}
	& \multicolumn{3}{c}{Compression (log-gap pp)} \\
	\cmidrule(lr){2-3}
	\cmidrule(lr){4-6}
 
	& $I_{\mathrm{direct}}$
	& $I_{\mathrm{all}}$
	& $A_{\mathrm{aligned}}$
	& $A_{\mathrm{neutral}}$
	& $\Psi$ \\
	\midrule
	$N = 20$
	& ${+0.095}_{[0.050, 0.208]}$
	& ${+0.099}_{[0.049, 0.226]}$
	& ${+0.122}_{[0.018, 0.252]}$
	& ${+0.017}_{[-0.070, 0.105]}$
	& ${+0.106}_{[0.047, 0.168]}$ \\
 
	$N = 100$
	& ${+0.124}_{[0.084, 0.169]}$
	& ${+0.138}_{[0.084, 0.201]}$
	& ${+0.133}_{[0.004, 0.238]}$
	& ${+0.005}_{[-0.103, 0.077]}$
	& ${+0.129}_{[0.079, 0.180]}$ \\
 
	\midrule
	$N{ = }100-N{ = }20$
	& ${+0.029}$
	& ${+0.039}$
	& ${+0.011}$
	& ${-0.012}$
	& ${+0.023}$ \\
 
	\bottomrule[1pt]
	\end{tabularx}
	\caption{Information alignment and feedback effects across population scales. Values are averaged over eight matched seed blocks, with seed-level ranges in brackets. $I_{\mathrm{direct}}$ and $I_{\mathrm{all}}$ measure aligned-minus-neutral target-flow responses; $A_{\mathrm{aligned}}$ and $A_{\mathrm{neutral}}$ quantify feedback-induced opportunity compression, with $\Psi=A_{\mathrm{aligned}}-A_{\mathrm{neutral}}$. Aligned information induces positive responses and stronger feedback compression, with a larger mean interaction at $N=100$.}
	\label{tab:v12_information_feedback_main}
\end{table*}

\cref{fig:information_feedback_chain,tab:v12_information_feedback_main} summarize the batch net-flow factorial experiment under proportional impact liquidity. Across eight matched seed blocks, aligned information produces positive signal-directed submission responses at both scales: $I_{\mathrm{direct}}$ averages $0.095$ and $0.124$, while $I_{\mathrm{all}}$ averages $0.099$ and $0.138$ at $N = 20$ and $N = 100$, respectively. Feedback compression is also stronger under aligned than neutral information, yielding positive interactions of $0.106$ and $0.129$~log-gap pp. The submitted-flow contrast captures order demand, while the feedback contrast captures the change in the valuation gap when cleared trades affect the close. The interaction is positive in all eight seed blocks at each scale, and its mean is $0.023$~log-gap pp larger at $N=100$. The difference in the mean interaction has two components. At $N=100$, average compression is $0.011$~log-gap pp higher under aligned information and $0.012$~log-gap pp lower under neutral information.

\paragraph{Signal-Aware Policy Substitution.}

\begin{table}[!t]
	\centering
	\small
	\setlength{\tabcolsep}{1mm}
	\begin{tabularx}{\linewidth}{@{}l|c|C|CCC@{}}
	\toprule[1pt]
	\multirow{2}[2]{*}{Scale} & \multirow{2}[2]{*}{Policy} & Signal
	& \multicolumn{3}{c}{Compression (log-gap pp)} \\
	\cmidrule(lr){3-3}
	\cmidrule(lr){4-6}
	& 
	& $I_{\mathrm{all}}$
	& $A_{\mathrm{aligned}}$
	& $A_{\mathrm{neutral}}$
	& $\Psi$ \\
	\midrule
	\multirow{2}{*}{$N = 20$} 
	& LLM & +0.099 & +0.122 & +0.017 & +0.106 \\
	& Rule & +0.153 & +0.136 & -0.012 & +0.149 \\
	\midrule
	\multirow{2}{*}{$N = 100$}
	& LLM & +0.138 & +0.133 & +0.005 & +0.129 \\
	& Rule & +0.154 & +0.147 & -0.004 & +0.151 \\
	\bottomrule[1pt]
	\end{tabularx}
	\caption{Signal-aware rule substitution preserves the direction of aggregate responses. Values are averaged over 8 matched seed blocks under proportional impact liquidity. Both policies yield positive $I_{\mathrm{all}}$, $A_{\mathrm{aligned}}$, and $\Psi$ at both population sizes.}
	\label{tab:policy_substitution_main}
\end{table}

\cref{tab:policy_substitution_main} tests whether the information-order-flow-feedback mechanism depends on the LLM policy. Starting from the common Day~3 state, we replace eight LLM policies with a frozen signal-aware rule while matching agent resources, population composition, public information, external paths, market depth, and feedback settings. Both policy ecologies exhibit positive $I_{\mathrm{all}}$, $A_{\mathrm{aligned}}$, and $\Psi$ across scales. The rule policy yields $\left(I_{\mathrm{all}},\Psi\right)=\left(0.153,0.149\right)$ at $N=20$ and $\left(0.154,0.151\right)$ at $N=100$, compared with LLM effects of $\left(0.099,0.106\right)$ and $\left(0.138,0.129\right)$. The sign agreement shows that the tested signal-aware rule can reproduce the direction of the aggregate responses.

\paragraph{Private-Signal Robustness.}

At $N=20$ (eight seeds), we replace the public card with informative or placebo private valuations and retain the same feedback on/off design. All estimates and intervals below are in log-gap pp. The interaction remains positive ($\Psi=A_{\mathrm{info}}-A_{\mathrm{placebo}}=0.167$, interval $\left[0.057,0.277\right]$), while the interval for $A_{\mathrm{info}}$ includes zero ($0.117$, $\left[-0.008,0.243\right]$). The private-signal interaction stays positive with square-root impact ($\gamma=0.5$, estimate $0.134$, interval $\left[0.042,0.227\right]$) and on Day~19, eleven days after the signal ends (estimate $0.172$, interval $\left[0.056,0.288\right]$).

\subsection{Checkpointed Policy Adaptation}

\paragraph{Checkpoint Protocol and Metrics.}

Under exogenous batch pricing with scaled depth, \textsc{Static} retains the current policy, whereas \textsc{Sham} and \textsc{True} regenerate it using a same-class peer outcome and the agent's own outcome, respectively. Each policy is evaluated under matched persistent ($P$) and reversal ($R$) continuations. For outcome $Y$ under continuation $r\in\left\{P,R\right\}$, define the generic refresh, incremental own-outcome, and cross-continuation contrasts as
\begin{equation}
\begin{aligned}
    G_r\left(Y\right) &= Y_r^{\textsc{Sham}}-Y_r^{\textsc{Static}},\\
    O_r\left(Y\right) &= Y_r^{\textsc{True}}-Y_r^{\textsc{Sham}},\\
    H\left(Y\right) &= O_P\left(Y\right)-O_R\left(Y\right).
\end{aligned}
\label{eq:checkpoint_contrasts}
\end{equation}
Outcomes include benchmark-adjusted return, post-update order L1, submitted-buy share, and target-buy share, measuring relative performance, immediate order adjustment, overall buy propensity, and target allocation, respectively.

\paragraph{Effects of Own-Outcome Updates.}

\begin{table}[!t]
	\centering
	\small
	\setlength{\tabcolsep}{1mm}
	\begin{tabularx}{\linewidth}{@{}l|cc|cc|C@{}}
	\toprule[1pt]
	\multirow{2}[2]{*}{Diagnostic} & \multicolumn{2}{c|}{Persistent}
	& \multicolumn{2}{c|}{Reversal}
	& \multirow{2}[2]{*}{$H$} \\
	\cmidrule(lr){2-3}
	\cmidrule(lr){4-5}
	& $G_P$ & $O_P$ & $G_R$ & $O_R$ & \\
	\midrule
	Benchmark-adj. return
	& -0.513 & -0.020 & -0.179 & +0.023 & -0.043 \\
	Post-update order L1
	& +0.520 & -0.715 & +0.905 & +0.804 & -1.519 \\
	Submitted-buy share
	& -15.465 & -1.408 & +1.304 & -1.650 & +0.242 \\
	Target-buy share
	& +6.814 & -2.718 & -3.777 & -1.567 & -1.151 \\
	\bottomrule[1pt]
	\end{tabularx}
	\caption{Checkpointed own-outcome updates change orders with small incremental return contrasts. Values are mean matched contrasts across three scenarios, in pp. $G$ compares \textsc{Sham} with \textsc{Static}, and $O$ compares \textsc{True} with \textsc{Sham}. $H=O_P-O_R$ compares the incremental effects across persistent ($P$) and reversal ($R$) continuations.}
	\label{tab:reflection_summary}
\end{table}

\cref{tab:reflection_summary} compares the incremental effect of own-outcome updates with the effect of a generic policy refresh. The own-outcome contrasts show changes in eligible orders and target-buy share. Mean benchmark-adjusted return contrasts are near zero under both continuations ($O_P=-0.020$~pp, $O_R=+0.023$~pp, and $H=-0.043$~pp across three scenarios).

\section{Conclusion}

\textsc{ReflexiveMarket} uses matched counterfactual interventions to examine how opportunities evolve in endogenous LLM-agent markets. In the order book, proportional capacity scaling removes unfilled buy notional and reverses the population contrast in market return. The component-wise intervention attributes the recovery in mean agent return mainly to matching depth, and residual signal-edge attenuation remains under scaled depth. In batch net flow, aligned information strengthens feedback-induced valuation-gap compression at both tested scales. A separate private-signal experiment also yields a positive interaction. Signal-aware rule substitution preserves the direction of the public-information effects. In the separate checkpoint experiment, own-outcome updates alter subsequent orders and yield near-zero mean incremental benchmark-adjusted return contrasts.

\section*{Acknowledgments}

This work was supported in part by the National Natural Science Foundation of China under Grants 62271361 and 62301213, the Hubei Provincial Science and Technology Programs under Grants 2024BAB039 and 2026AFB663,
and the Fundamental Research Funds for the Central Universities under Grant 104972026KFYzxk0029.

\bibliography{aaai2027}

\clearpage
\input{appendix}

\end{document}

%% file: appendix.tex
\setcounter{secnumdepth}{1}
\appendix
\section*{Supplementary Appendix}
\setcounter{table}{0}
\setcounter{figure}{0}
\setcounter{equation}{0}
\renewcommand{\thetable}{S\arabic{table}}
\renewcommand{\thefigure}{S\arabic{figure}}
\renewcommand{\theequation}{S\arabic{equation}}

This appendix documents the simulator rules, the construction of matched experimental arms, extended scaling and substitution results, and the complete checkpointed policy analysis.

\section{Clearing Implementation and Calibration}
\label{app:clearing}

\subsection{Transaction-Level Order Book}
Crossing client orders trade at the midpoint of their limit prices. A residual order can execute against a broker at a candidate price $p^{\mathrm{deal}}=pu$, where $p$ is the prevailing transaction reference price and $u\sim\mathcal U[0.995,1.005]$. An execution must satisfy both the client limit and settlement constraints. Unmatched quantities remain in the residual order record.

The main paper gives the per-fill update. The recent-history term starts at $\Delta_h=0$ and becomes active when sufficient price history is available. The reference quantity $V$ is the registered stock-specific capacity parameter. After each fill, the updated price becomes the reference for the next match. Runs with identical aggregate signed quantities can therefore close at different prices if their transaction prices, quantities, or order sequence differ.

\subsection{Batch Execution Prices and Allocation}
Crossing client orders trade first. The buy and sell sides of each matched client trade cancel in net flow when valued at a common reference price. The residual orders clear against an external liquidity provider. For a candidate allocation, $B^{\mathrm{clr}}_{k,t}$ and $S^{\mathrm{clr}}_{k,t}$ denote the cleared buy and sell quantities multiplied by the entering price $P_{k,t}$. The impact liquidity $L_{k,t}$ is expressed in the same currency units. Using the main paper's definitions of cleared flow and clipped impact, the midpoint and client-side execution prices are
\begin{equation}
\begin{aligned}
    M^{\mathrm{exe}}_{k,t}
    &=P_{k,t}\exp\left(
       \frac{\phi\left(q^{\mathrm{clr}}_{k,t}\right)}{1+\gamma}\right),\\
    P^{B,\mathrm{exe}}_{k,t}
    &=M^{\mathrm{exe}}_{k,t}\exp\left(\delta/2\right),\\
    P^{S,\mathrm{exe}}_{k,t}
    &=M^{\mathrm{exe}}_{k,t}\exp\left(-\delta/2\right).
\end{aligned}
\label{eq:app-batch-execution-prices}
\end{equation}
The full log bid-ask spread is $\delta=0.002$. Execution prices determine order eligibility, while cleared orders determine those prices. The allocator recomputes both until the fill signature stabilizes, with a 20-iteration limit and an error on cycling or nonconvergence.

The baseline log return is $r^{\mathrm{base}}_{k,t}=\log(1+R^{\mathrm{ext}}_{k,t})$. The closing-price switch holds the client-crossing price, residual execution prices, spread, order priority, limit eligibility, cash and inventory constraints, and allocation algorithm fixed as rules. Subsequent price paths can induce different orders and realized executions.

The base impact-liquidities for the three stock identifiers $0$, $1$, and $2$ are $1{,}362{,}340$, $1{,}338{,}000$, and $1{,}067{,}250$ simulation currency units, respectively. The multiplier is $1$ at $N=20$ and $5$ at $N=100$.

The 20- and 40-day scaling experiments, the capacity comparison, and the replay-balanced opportunity episodes use the transaction-level protocol. The information-feedback factorial and policy substitution use batch clearing. Checkpointed policy updating also uses batch clearing, with $\eta_{\mathrm{FB},t}=0$ throughout.

\section{Matched Experiments and Metrics}
\label{app:protocols}

\subsection{Agent Ecology and Cohort Assignment}
\label{sec:app-agent-ecology}

The population-scaling, capacity, and information-feedback experiments use the same ten functional agent classes, including eight model-backed and two native rule-based classes. Class-count schedules vary across protocols. Within each block, all model-backed classes share the same model endpoint and inference configuration; the main experiments use DeepSeek-V4-Pro. Behavioral diversity therefore arises from class-specific prompts, memory states, analytical modules, portfolio transformations, and order-generation pipelines rather than from different underlying models.

\begin{table*}[!t]
    \centering
    \small
    \setlength{\tabcolsep}{1mm}
    \begin{tabularx}{\linewidth}{@{}l|l|l|cc@{}}
        \toprule[1pt]
        Agent class
        & Functional role
        & Cohort
        & \makecell{Order book\\ $N=20/50/100$}
        & \makecell{IF\\ $N=20/100$} \\
        \midrule
        \texttt{MemoryAgent}~\cite{lee2025llm}
        & Memory-based LLM trader
        & Postprocessed text
        & $2/5/10$ & $2/10$ \\

        \texttt{DeMAgent}~\cite{ma2026evolving}
        & Memory and technical-analysis LLM
        & Direct text
        & $2/5/10$ & $2/10$ \\

        \texttt{ArenaTrader}~\cite{ma2025arena}
        & Debate-style LLM trader
        & Direct text
        & $2/5/10$ & $2/10$ \\

        \texttt{LLM\_Agent}~\cite{xu2026deepseek}
        & Baseline LLM decision agent
        & Direct text
        & $2/5/10$ & $2/10$ \\

        \texttt{SmartTechAgent}~\cite{singh2026aihedgefund}
        & Technical and risk-control hybrid
        & Postprocessed text
        & $2/5/10$ & $2/10$ \\

        \texttt{QuantAgentTrader}~\cite{li2025quantagents}
        & Trend and pattern quant pipeline
        & Postprocessed text
        & $2/5/10$ & $2/10$ \\

        \texttt{StockSimAgent}~\cite{papadakis2025stocksim}
        & Fundamental/news multi-analyst pipeline
        & Background
        & $2/5/10$ & $2/10$ \\

        \texttt{BLMAgent}~\cite{lee2025llm}
        & Black-Litterman portfolio optimizer
        & Postprocessed text
        & $2/5/10$ & $2/10$ \\

        \texttt{Tech}~\cite{brock1992simple}
        & Rule-based technical participant
        & Background
        & $2/5/10$ & $2/10$ \\

        \texttt{Virtual}~\cite{mcgroarty2018high}
        & Passive or rule-based participant
        & Background
        & $2/5/10$ & $2/10$ \\
        \bottomrule[1pt]
    \end{tabularx}
    \caption{Registered agent ecology and prospective cohort assignment. Population entries report class counts in the scale order shown in each column. Cohort labels are fixed before execution and are used only for the information-feedback (IF) decomposition.}
    \label{tab:app-agent-ecology}
\end{table*}

\Cref{tab:app-agent-ecology} summarizes functional roles, information-feedback cohorts, and population schedules. Order-book experiments use the registered 20-agent composition. At $N=50$ and $N=100$, the ten-class cycle assigns five and ten agents per class, respectively. The information-feedback experiment uses a balanced ecology with two agents per class at $N=20$ and ten agents per class at $N=100$.

Cohorts are fixed before execution. The direct-text cohort contains \texttt{ArenaTrader}, \texttt{DeMAgent}, and \texttt{LLM\_Agent}, whose model outputs directly map to economic orders. The postprocessed-text cohort contains \texttt{BLMAgent}, \texttt{MemoryAgent}, \texttt{QuantAgentTrader}, and \texttt{SmartTechAgent}, whose outputs are transformed by class-specific memory, technical, risk-control, or portfolio modules. The background cohort contains \texttt{StockSimAgent}, \texttt{Tech}, and \texttt{Virtual}; the latter two use native rule-based policies, while \texttt{StockSimAgent} follows a fundamental/news multi-analyst pipeline.

The matched opportunity card is provided to the eight text-capable classes. Rule-based classes are excluded from the text-exposure denominator but remain in market-wide order flow and price formation. Cohort assignment is independent of opportunity recognition, agreement, order direction, or realized outcome.

\subsection{Population Scaling Metrics}
\label{sec:app-diagnostic-windows}

Let $\mathcal{K}$ denote the set of $K$ traded stocks and let $r_{k,t}=P_{k,t}/P_{k,t-1}-1$ be the daily return of stock $k$. The daily equal-weight market return is
\begin{equation}
    r_t^{m}=\frac{1}{K}\sum_{k\in\mathcal{K}}r_{k,t}.
\end{equation}
Early market drift is the signed mean market return over the first five trading days,
\begin{equation}
    \mathrm{EarlyDrift}_{1:5} =\frac{1}{5}\sum_{t=1}^{5}r_t^{m}.
\end{equation}
Cumulative equal-weight market return is computed as the arithmetic mean of the terminal buy-and-hold stock returns,
\begin{equation}
    R_T^{m}
    =\frac{1}{K}\sum_{k\in\mathcal{K}}
    \left(\frac{P_{k,T}}{P_{k,0}}-1\right),
\end{equation}
rather than as the compounded return of a daily rebalanced portfolio. For agent $i$, cumulative portfolio return is $R_{i,T}=W_{i,T}/W_{i,0}-1$, where $W_{i,t}$ denotes marked-to-market wealth. Mean agent return is $N^{-1}\sum_i R_{i,T}$. If $\bar R_{c,T}$ denotes the mean return of prespecified class $c$, between-class return dispersion is the population standard deviation
\begin{equation}
    \sigma_{\mathrm{class}}
    =
    \left[
    \frac{1}{C}\sum_{c=1}^{C}
    \left(\bar R_{c,T}-\frac{1}{C}\sum_{c'=1}^{C}\bar R_{c',T}\right)^2
    \right]^{1/2}.
\end{equation}

For each valid public-board observation at day $t$, let $k_t^{\mathrm{top}}$ be the top-ranked stock based only on information available through day $t$. The corresponding signal edge is the next-day market-adjusted return
\begin{equation}
    e_t^{\mathrm{sig}}
    =
    r_{k_t^{\mathrm{top}},t+1}-r_{t+1}^{m},
\end{equation}
averaged over all valid board days. This metric characterizes realized public-signal follow-through within the simulator and is not interpreted as real-market alpha.

The main paper defines unfilled buy notional. The metric is missing when no buy notional is submitted. Residual day-end rows contribute their unexecuted notional.

\subsection{Replay-Balanced Scaled-Depth Diagnostics}
The replay-balanced scaled-depth experiment (\textsc{SD-RB}) injects a stock-specific opportunity on Days~3-7. The pre-event window is Days~1-2. Because the board is lagged, we measure the response over Days~4-7 ($W_R$) and the post-event edge over Days~8-12 ($W_P$). Let $a\in\{T,C\}$ denote the opportunity treatment or its matched control. For each arm, $s_a(W)$ is the target's share of buy notional submitted during window $W$. Let $e_{a,t}=r_{a,k^\star,t}-r^m_{a,t}$ denote the target's daily return in excess of the equal-weight daily market return and $m_a(W)$ its mean absolute value over $W$. The arm-level inputs to the main-paper diagnostics are
\begin{equation}
\begin{aligned}
    s_a\left(W\right)&=
      \frac{\sum_{t\in W} b_{k^\star,t}^{\mathrm{sub},a}}
           {\sum_{t\in W}\sum_k b_{k,t}^{\mathrm{sub},a}},\\
    m_a\left(W\right)&=\frac{1}{\left|W\right|}\sum_{t\in W}\left|e_{a,t}\right|.
\end{aligned}
\label{eq:app-arm-level-diagnostics}
\end{equation}
Target-buy lift is a between-arm contrast. Post-window absolute edge is a level, and edge decay is a within-arm time contrast. A positive decay indicates a smaller mean absolute edge in the post-event window.

The matched-control baseline for target-buy lift is $s_C(W_R)$. A separate uniform-allocation diagnostic uses baseline $1/K$ and is labeled ``lift versus uniform''.

\subsection{Information-Feedback Arms and Cohort Accounting}

Days~0-3 form the exact-replay prefix with closing-price feedback disabled. The opportunity is initialized at the Day~3 close. The valuation card is active on Days~4-8, followed by an information-off window on Days~9-11. The enabled feedback arm uses closing-price feedback on Days~4-11. Before inference, a seed-hashed counterbalanced schedule fixes execution order. Each arm uses a separate market database.

At $N=100$, the balanced ecology is a fivefold replication of the $N=20$ resource block. A seed-determined subset of 20 agents preserves class, persona, per-agent resources, and stochastic-stream keys from the smaller configuration. The two scales generate separate decisions as their market states evolve.

We form the submitted-flow and Day~8 log-valuation-gap contrasts within each seed and scale before averaging. The main paper gives the signed flow normalization, reference-value path, and gap contrasts. Within a stock and scale, all cohorts share the same impact-liquidity denominator, so both normalized submitted flows and their aligned-minus-neutral contrasts are additive:
\begin{equation}
\begin{aligned}
    q^{\mathrm{sub}}_{k,\mathrm{all},t}
      &=q^{\mathrm{sub}}_{k,\mathrm{direct},t}
        +q^{\mathrm{sub}}_{k,\mathrm{post},t}
        +q^{\mathrm{sub}}_{k,\mathrm{background},t},\\
    I_{\mathrm{all}}
      &=I_{\mathrm{direct}}+I_{\mathrm{post}}+I_{\mathrm{background}}.
\end{aligned}
\label{eq:app-cohort-additivity}
\end{equation}
The subscripts refer to cohorts assigned before execution. The flow response uses submitted orders, and the closing-price rule uses cleared trades.

\subsection{Decision Inputs and Audit Records}
Each agent makes one trading decision per simulated day. Model-backed agents see the public board and class-specific state. The batch signal, when present, enters as a public valuation card or a private valuation, depending on the arm. In direct-text classes the model output maps directly to an order. Postprocessed classes use memory, technical indicators, risk rules, or portfolio targets before that mapping. The fundamental/news class aggregates analyst outputs based on simulated information inputs. In the checkpoint experiment the decision record also includes the policy card, and the update record identifies the historical outcome packet. Prompt inputs, outputs and their correspondence to submitted orders form part of the audit record.

\paragraph{Metric guide.}
\emph{Unfilled buy notional} is the unexecuted fraction of submitted buy value. \emph{Target-buy lift} is the treatment-minus-control difference in the target's share of submitted buy value. \emph{Return edge} is the target's realized return in excess of the daily equal-weight market return. \emph{Valuation gap} is the target's relative log reference-to-close discrepancy. \emph{Closing-price feedback} is the contribution of cleared net flow to the next official closing price.

\section{Extended Results and Robustness}
\label{app:extended_results}

\subsection{Fixed-Depth Results Across Horizons}

\begin{table*}[!t]
	\centering
	\small
	\begin{tabularx}{\linewidth}{@{}c|l|CCCCC@{}}
	\toprule[1pt]
	Horizon & Scale & {Drift (\%)}
	& {Market return (\%)} & {Dispersion (pp)}
	& {Buy unfilled (\%)} & {Agent return (\%)} \\
	\midrule
	\multirow{3}{*}{\rotatebox[origin=c]{90}{\textsc{D20}}}
	& $N=20$
	& ${0.522}_{[0.163, 0.841]}$
	& ${8.23}_{[6.25, 10.87]}$
	& ${4.86}_{[4.52, 5.25]}$
	& ${0.0}_{[0.0, 0.0]}$
	& ${15.77}_{[14.30, 17.64]}$ \\

	& $N=50$
	& ${0.315}_{[0.198, 0.432]}$
	& ${3.10}_{[1.33, 4.32]}$
	& ${3.73}_{[2.85, 4.64]}$
	& ${16.1}_{[14.8, 18.4]}$
	& ${10.82}_{[9.98, 11.45]}$ \\

	& $N=100$
	& ${0.052}_{[-0.068, 0.146]}$
	& ${-0.14}_{[-0.97, 0.71]}$
	& ${1.35}_{[0.84, 1.99]}$
	& ${73.5}_{[68.5, 76.4]}$
	& ${5.49}_{[5.15, 5.73]}$ \\

	\midrule
	\multirow{3}{*}{\rotatebox[origin=c]{90}{\textsc{D40}}}
	& $N=20$
	& ${0.461}_{[0.451, 0.472]}$
	& ${14.62}_{[11.85, 16.17]}$
	& ${13.71}_{[12.87, 14.40]}$
	& ${0.9}_{[0.0, 2.7]}$
	& ${36.17}_{[33.42, 37.64]}$ \\

	& $N=50$
	& ${0.135}_{[0.121, 0.159]}$
	& ${3.93}_{[2.30, 6.46]}$
	& ${9.63}_{[8.96, 10.61]}$
	& ${32.4}_{[28.5, 36.3]}$
	& ${22.76}_{[22.13, 23.52]}$ \\

	& $N=100$
	& ${0.117}_{[0.103, 0.131]}$
	& ${1.09}_{[0.08, 2.71]}$
	& ${9.02}_{[8.46, 9.50]}$
	& ${81.6}_{[78.0, 85.3]}$
	& ${11.59}_{[11.23, 12.19]}$ \\
	\bottomrule[1pt]
	\end{tabularx}
	\caption{Cross-horizon population scaling under fixed trading capacity. Values are means across three matched seeds, with seed-level ranges in brackets. The drift diagnostic denotes first-five-day early market drift for D20 and mean absolute residual market drift over Days~16-40 for D40. Dispersion denotes the cross-stock cumulative-return spread for D20 and the between-class agent-return standard deviation for D40. At both horizons, larger populations exhibit lower realized outcomes and substantially higher unfilled buy notional.}
	\label{tab:fixed_depth_transposed}
\end{table*}

\begin{figure}[!t]
	\centering
	\includegraphics[width=\linewidth]{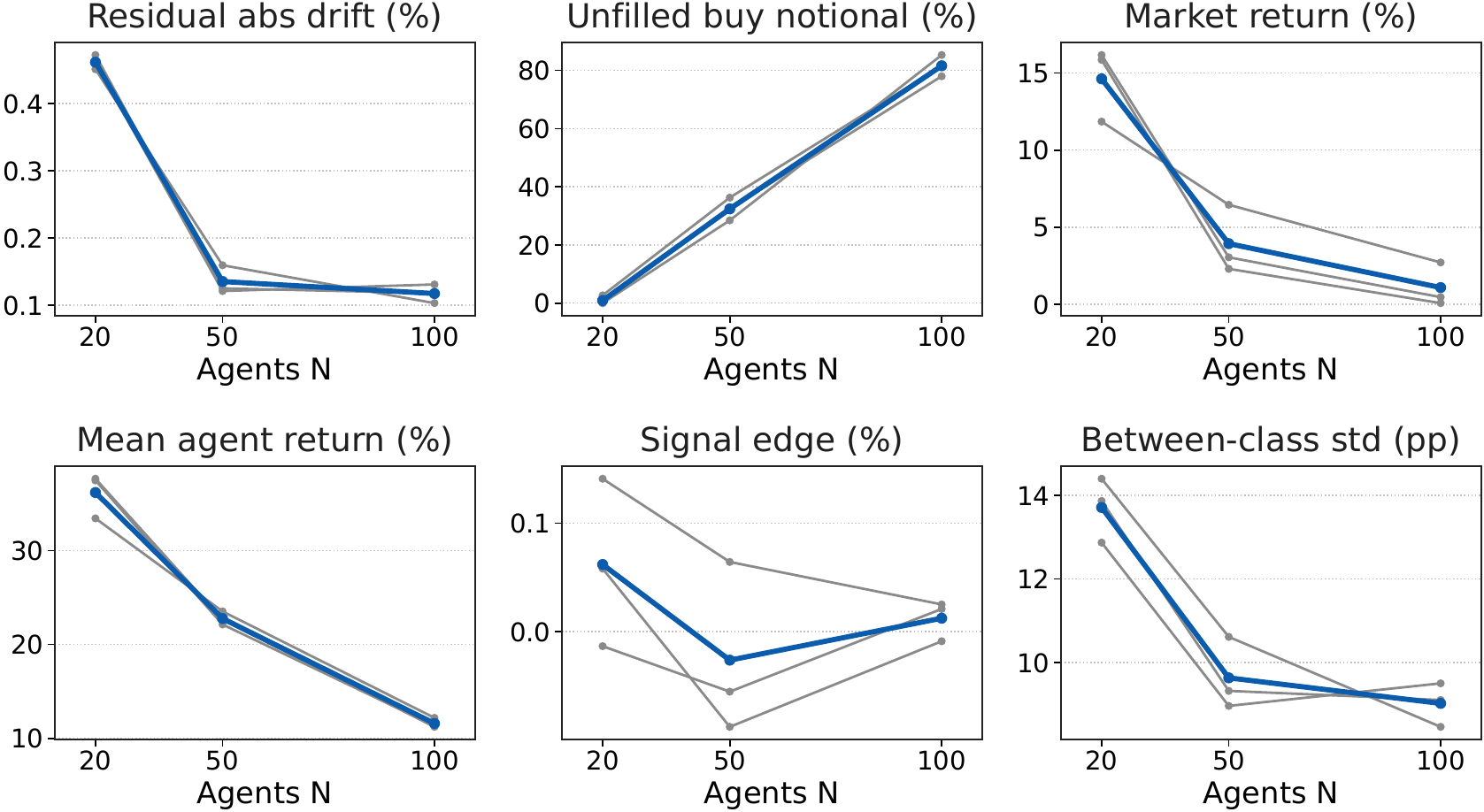}
	\caption{Longer-horizon population scaling under fixed trading capacity. Thin gray lines represent matched seeds, and bold lines denote cross-seed means. Increasing population reduces late-window residual drift, market return, and mean agent return, while substantially increasing unfilled buy notional.}
	\label{fig:d40}
\end{figure}

\Cref{tab:fixed_depth_transposed} combines the 20- and 40-day fixed-depth comparisons and retains the seed-level ranges. The main paper shows the 20-day trajectories, and \Cref{fig:d40} shows the corresponding 40-day trajectories. At 20 days, unfilled buy notional rises from $0.0\%$ to $73.5\%$ between $N=20$ and $N=100$, while the cross-stock return spread falls from $4.86$ to $1.35$ pp. The separate between-class agent-return standard deviations at $N=20,50,100$ are $5.82$, $4.56$, and $3.86$ pp. The next-day market-adjusted edge of the top-ranked stock remains mixed.

At 40 days, mean absolute residual drift over Days~16-40 falls from $0.461\%$ to $0.117\%$ across the endpoint populations, with declines in all three matched seeds. Market return falls from $14.62\%$ to $1.09\%$, and unfilled buy notional rises from $0.9\%$ to $81.6\%$. Since the longer runs retain fixed depth, their late drift reflects the joint effects of population, execution pressure, and price formation.

\subsection{Independent Depth and Impact Ablation}
The main paper reports a $2\times2$ ablation that varies available matching depth and impact liquidity by factors of 1 or 5 at $N=100$, using three seeds and a 20-day horizon. The depth-only mean-agent-return gain is $8.66$ pp with paired 95\% CI $[2.2,15.1]$ pp. The impact-only arm still has 76.92\% unfilled buy notional. This is a separate run set from the joint capacity scaling and the fixed-depth sweep. At $N=20$, the fixed and proportional-depth settings coincide, but independent model draws were used for the two reported baselines.

\subsection{Paired Public-Signal Effects}

\begin{figure}[!t]
    \centering
    \includegraphics[width=\linewidth]{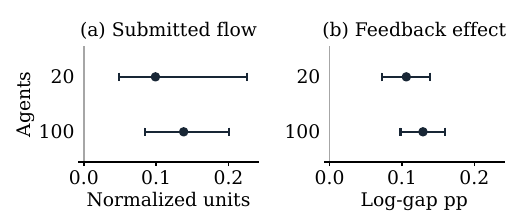}
    \caption{Aligned information raises submitted flow toward the target, and feedback narrows the valuation gap. (a) shows $I_{\mathrm{all}}$ with seed ranges. (b) shows $\Psi$ with 95\% confidence intervals. Both panels show means over eight seed blocks.}
    \label{fig:feedback_uncertainty}
\end{figure}

\begin{table}[!t]
    \centering
    \small
    \begin{tabularx}{\linewidth}{@{}c|CCC@{}}
    \toprule[1pt]
    Seed & $\Psi_{20}$ & $\Psi_{100}$ & $\Psi_{100}-\Psi_{20}$ \\
    \midrule
    1 & 0.072 & 0.139 & +0.067 \\
    2 & 0.129 & 0.164 & +0.035 \\
    3 & 0.089 & 0.079 & $-0.010$ \\
    4 & 0.147 & 0.161 & +0.014 \\
    5 & 0.047 & 0.096 & +0.049 \\
    6 & 0.101 & 0.106 & +0.006 \\
    7 & 0.168 & 0.180 & +0.012 \\
    8 & 0.093 & 0.104 & +0.011 \\
    \midrule
    Mean & 0.106 & 0.129 & +0.023 \\
    95\% CI & [0.072, 0.139] & [0.098, 0.160] & [0.002, 0.044] \\
    \bottomrule[1pt]
    \end{tabularx}
    \caption{Paired public-signal feedback interactions across population sizes. Units are log-gap pp. Differences are computed within blocks before rounding.}
    \label{tab:paired_feedback}
\end{table}

\Cref{fig:feedback_uncertainty} displays the aggregate responses and their uncertainty. \Cref{tab:paired_feedback} reports the eight paired differences. The interaction is positive at each population in all eight blocks. The contrast between scales is positive in seven blocks, with a mean of $0.023$ log-gap pp.

\subsection{Private Valuations and Price-Rule Sensitivity}

\begin{table}[!t]
    \centering
    \small
    \begin{tabularx}{\linewidth}{@{}l|CC@{}}
    \toprule[1pt]
    Private-signal contrast & Mean & 95\% CI \\
    \midrule
    $A_{\mathrm{informative}}$ & 0.117 & [$-0.008$, 0.243] \\
    $A_{\mathrm{placebo}}$ & $-0.050$ & [$-0.206$, 0.107] \\
    $\Psi$ & 0.167 & [0.057, 0.277] \\
    \bottomrule[1pt]
    \end{tabularx}
    \caption{Informative private valuations strengthen feedback compression without a public card. Results are in log-gap pp over eight seed blocks at $N=20$.}
    \label{tab:private_feedback}
\end{table}

\begin{table}[!t]
    \centering
    \small
    \begin{tabularx}{\linewidth}{@{}L|C|CC@{}}
    \toprule[1pt]
    Impact rule & Day & $\Psi$ & 95\% CI \\
    \midrule
    Linear & 8 & 0.167 & [0.057, 0.277] \\
    Linear & 19 & 0.172 & [0.056, 0.288] \\
    Square root & 8 & 0.134 & [0.042, 0.227] \\
    \bottomrule[1pt]
    \end{tabularx}
    \caption{The private-signal interaction persists across price rules and after signal removal. Values are in log-gap pp. Signals stop after Day~8.}
    \label{tab:feedback_sensitivity}
\end{table}

The private factorial crosses informative and placebo valuations with closing-price feedback on and off, with no public card. The interaction contrasts the two feedback effects using the same valuation-gap outcome. Both arm-specific confidence intervals in \Cref{tab:private_feedback} include zero, while the interaction interval lies above zero. \Cref{tab:feedback_sensitivity} evaluates linear and square-root impact, and the persistence of the linear interaction through Day~19. The positive interaction remains observable under each reported condition.

\subsection{Policy Substitution Under Scaled Liquidity}

Starting from the common Day~3 state, we replace eight LLM policies with a frozen signal-aware rule while matching agent resources, population composition, public information, external paths, depth, and feedback settings. The main paper reports the matched contrasts for both policies. Aligned information continues to produce positive market-wide flow responses and positive feedback interactions at both population sizes. The magnitude of $\Psi$ measures edge compression under these interventions. The comparison evaluates the direction of signal-conditioned flow and gap compression.

\section{Checkpointed Outcome-Conditioned Policy Updating}
\label{app:checkpointed_policy}

\subsection{Design and Replay Protocol}

The policy-updating experiment uses a checkpointed $3\times2$ design with strategy condition $c\in\{\textsc{Static},\textsc{Sham},\textsc{True}\}$ and held-out continuation $r\in\{P,R\}$, denoting persistent and reversal regimes. Each seed-target block contains all six cells. The formal blocks are Seed~2-A, Seed~3-B, and Seed~4-C, and the seed-target block is the independent experimental unit.

All cells use $N=20$, exogenous batch pricing, and capacity-controlled market depth fixed at the $N=100$ reference level. Days~0-4 form the baseline, Days~5-9 contain the common cross-sectional shock episode, and the outcome checkpoint is taken after Day~9. A single structured policy update becomes effective on Day~10 and is used through Days~10-14; terminal portfolio values are evaluated at the Day-15 boundary. Ordinary within-run reflection is disabled.

\paragraph{Policy Conditions.}
The proportional ecology contains two agents from each of ten prespecified classes. The \textsc{Tech} and \textsc{Virtual} classes are not updated, leaving 16 update-eligible agents. Under \textsc{Static}, no update call is made, and the existing policy state is retained. Under \textsc{True}, each eligible agent receives its own normalized Day~5-9 outcome packet. The packet records portfolio return, stock-level contribution, maximum drawdown, submitted and executed quantities, quantity-based fill rate, and constraint hits, without including future information.

Under \textsc{Sham}, each recipient instead receives the outcome packet of a different agent from the same class. The mapping is a deterministic within-class derangement and therefore contains no self-matches. Agent identifiers are removed, and monetary quantities are normalized by wealth, so the \textsc{True} and \textsc{Sham} packets have the same schema and expose the same aggregate market context. Consequently, \textsc{Sham} controls for the generic effect of receiving update text, while the \textsc{True}-minus-\textsc{Sham} contrast isolates the incremental effect of agent-specific outcome content.

\begin{table*}[!t]
    \centering
    \small
    \begin{tabularx}{\linewidth}{@{}l|C|CC|CC|C@{}}
    \toprule[1pt]
    Metric & Unit & $G_P$ & $O_P$ & $G_R$ & $O_R$ & $H$ \\
    \midrule
    Benchmark-adjusted return
    & pp & -0.513 & -0.020 & -0.179 & +0.023 & -0.043 \\

    Agent maximum drawdown
    & pp & +0.001 & -0.001 & 0.000 & -0.003 & +0.002 \\

    Day-10 order L1
    & pp & +0.520 & -0.715 & +0.905 & +0.804 & -1.519 \\

    Submitted buy share
    & pp & -15.465 & -1.408 & +1.304 & -1.650 & +0.242 \\

    Target-buy share
    & pp & +6.814 & -2.718 & -3.777 & -1.567 & -1.151 \\

    Submitted buy HHI
    & pp & -2.624 & +1.127 & +0.376 & +1.026 & +0.101 \\

    Gross submitted notional
    & $10^3$ currency
    & -146.785 & +31.947 & -437.122 & +19.050 & +12.897 \\

    Conditional terminal stock HHI
    & pp & +1.752 & -2.935 & +2.878 & -0.046 & -2.889 \\

    Terminal cash share
    & pp & +9.805 & +1.090 & -0.201 & +0.906 & +0.185 \\

    Mean absolute normalized flow
    & unitless
    & -0.00778 & -0.00192 & -0.01545 & +0.00370 & -0.00562 \\
    \bottomrule[1pt]
    \end{tabularx}
    \caption{Complete checkpointed reflection diagnostics. Entries are mean-matched contrasts across three independent seed-target blocks. $G$ measures generic strategy refresh, $O$ measures the incremental own-outcome effect, and $H=O_P-O_R$ measures continuation dependence.}
    \label{tab:reflection_full_diagnostics}
\end{table*}

\paragraph{Continuation Construction.}
Persistent and reversal cells share an identical Day~0-9 prefix and the same common post-checkpoint return component. Let $u_{t,k}^{A}$ denote the stock-specific cross-sectional innovation during Days~5-9. For $j=0,\ldots,4$, the post-checkpoint innovations satisfy
\begin{equation}
\begin{aligned}
    u_{10+j,k}^{P} &= u_{5+j,k}^{A},\\
    u_{10+j,k}^{R} &= -u_{5+j,k}^{A}.
\end{aligned}
\end{equation}
The persistent continuation therefore repeats the cross-sectional shock pattern, whereas the reversal continuation preserves its magnitude and reverses its direction. Continuation identity is not included in the strategy-update prompt. Each \textsc{True} or \textsc{Sham} update response is generated once and replayed exactly across its two continuations.

All formal cells are regenerated from Day~0 using exact response replay through Day~9. Replay entries are bound to the prompt hash, requested and returned model, agent identity, and ordered occurrence. Missing, reordered, or hash-mismatched calls invalidate the cell. Days~10-14 use separate live trading calls for the two continuations. Exogenous pricing fixes the official close-price path, but orders may still change executions, volume, intraday states, and later agent observations; the experiment is therefore not a fully frozen market replay.

Strategy generation uses \texttt{deepseek-v4-Pro} with temperature zero. Across the three blocks, the factorial design yields 18 cells.

\subsection{Supplementary Diagnostic Definitions}

The main paper defines the checkpoint contrasts and dividend-adjusted benchmark. The reported means weight the three seed-target blocks equally. A common pre-checkpoint baseline cancels within each block. Benchmark-adjusted return averages all 20 agents. A separate sensitivity diagnostic applies the same calculation to the 16 update-eligible agents.

The Day-9-to-Day-10 L1 distance between submitted-notional vectors measures immediate order adjustment. Let $v_{i,k,a,t}$ be agent $i$'s submitted notional for stock $k$ and side $a\in\{\mathrm{buy},\mathrm{sell}\}$ on day $t$. Then
\begin{equation}
    Y^{\mathrm{L1}}
    =
    \frac{100}{N}
    \sum_{i=1}^{N}
    \frac{
    \sum_{k,a}
    \left|v_{i,k,a,10}-v_{i,k,a,9}\right|
    }{
    W_{i,10}
    }.
\end{equation}
The L1 specification was finalized after execution and is exploratory. The protocol specifies an all-agent L1 calculation. The archived output labels the reported row as eligible-agent L1. The evaluation cohort for that row requires confirmation against the analysis records.

Let $B_{i,k,t}^{\mathrm{sub}}$ and $S_{i,k,t}^{\mathrm{sub}}$ denote submitted buy and sell notional. Overall post-update buy propensity is
\begin{equation}
    Y^{\mathrm{buy}}
    =
    100
    \frac{
    \sum_{t=10}^{14}\sum_{i,k}B_{i,k,t}^{\mathrm{sub}}
    }{
    \sum_{t=10}^{14}\sum_{i,k}
    \left(B_{i,k,t}^{\mathrm{sub}}+S_{i,k,t}^{\mathrm{sub}}\right)
    }.
\end{equation}
For the preregistered target $k^\star$, target allocation is
\begin{equation}
    Y^{\mathrm{target}}
    =
    100
    \frac{
    \sum_{t=10}^{14}\sum_i B_{i,k^\star,t}^{\mathrm{sub}}
    }{
    \sum_{t=10}^{14}\sum_{i,k}B_{i,k,t}^{\mathrm{sub}}
    }.
\end{equation}
The sums pool notionals across agents and post-update days before division.

Maximum drawdown is measured over the held-out wealth path. Submitted buy HHI measures the concentration of buy notional across stocks. Gross submitted notional is total submitted buy plus sell notional. Conditional terminal stock HHI summarizes stock concentration in final holdings, and terminal cash share measures final cash as a share of wealth. Mean absolute normalized flow captures the magnitude of net order pressure.

\subsection{Full Results and Audit}

\Cref{tab:reflection_full_diagnostics} reports both generic refresh ($G_r$) and incremental own-outcome effects ($O_r$). Own-outcome conditioning reduces target-buy share in both continuations while increasing buy HHI and terminal cash share. Order L1 changes direction between continuations. The return contrasts are $-0.020$ pp under persistence and $+0.023$ pp under reversal. Since official closes are fixed within each continuation, these differences reflect agent behavior and executions against a common market benchmark. The held-out suffixes use separate live calls, and the three seed-target blocks are the independent units.

The \textsc{True} and \textsc{Sham} runs were interleaved. The final \textsc{Static} runs were acquired earlier, so $G_r$ may also reflect run-period variation. Source episodes produced positive gross returns and zero drawdown on eligible paths, limiting conclusions about adaptation to actual losses. In the three blocks, the audit reports executable categorical strategy differences in $2/18$, $2/18$, and $1/18$ comparisons, respectively.

All 18 cells completed. In adaptive cells, the audit summary records 18 checkpoint update entries and 90 subsequent strategy-use entries per cell. The protocol specifies 16 update-eligible agents. The record counts and the number of eligible agents require reconciliation before the audit counts can be interpreted as per-agent coverage.